\pdfoutput=1
\documentclass[aps,prx,reprint,superscriptaddress,longbibliography,floatfix]{revtex4-2}
\usepackage{amsmath,amssymb,graphicx,bm,xcolor}
\usepackage{amsthm}
\usepackage{multirow}

\theoremstyle{plain}
\newtheorem{theorem}{Theorem}
\usepackage[colorlinks=true,citecolor=blue,urlcolor=blue,linkcolor=blue]{hyperref}

\newcommand{\HH}{\mathrm H}

\begin{document}
\raggedbottom
\title{Scaling Laws for Neural Quantum Error Decoding}

\author{Zhai Wang}
\affiliation{Department of Physics, Tsinghua University, Beijing 100084, China}

\author{Muchun Yang}
\affiliation{Department of Physics, Tsinghua University, Beijing 100084, China}

\author{Boyu Jin}
\affiliation{Zhejiang University, Hangzhou, China}

\author{Di Luo}
\thanks{diluo@tsinghua.edu.cn}
\affiliation{Department of Physics, Tsinghua University, Beijing 100084, China}
\affiliation{C.N. Yang Institute of Advanced Study, Tsinghua University, Beijing 100084, China}
\date{\today}

\begin{abstract}
We derive geometric and noise scaling laws for predictive information in quantum error correction (QEC) and use them to guide the design of generative neural decoders. For finite Calderbank--Shor--Steane (CSS) codes under independent Pauli noise, the mutual information across a cut in the joint syndrome--logical distribution has a leading low-noise term proportional to $p\log_2(1/p)$. Its coefficient is a channel-weighted count of single faults affecting both sides of the cut, linking code geometry and noise to a necessary memory bound for recurrent neural network (RNN) decoders. Exact and Monte Carlo calculations test the information scaling for toric, 2D color, and bivariate-bicycle (BB) codes. We use the geometric coefficient and noise dependence to calibrate empirical RNN-width relations and select candidate widths under likelihood-based criteria. Furthermore, optimizing the syndrome ordering and stabilizer-equivalent logical representative actively reshapes these scaling laws, lowering the required hidden width and improving trainability without altering the decoder architecture. Together, these results connect the physical fault structure of QEC codes to practical choices of neural decoder capacity and representation.
\end{abstract}

\maketitle

\section{Introduction}
Quantum error correction (QEC) protects quantum information against noise and is essential for fault-tolerant quantum computation. By encoding logical information in many physical qubits, syndrome measurements reveal errors without disturbing the encoded state~\cite{PhysRevA.52.R2493,PhysRevLett.77.793,RevModPhys.87.307,PhysRevA.55.900,10.1063/1.1499754,PhysRevA.86.032324}. Recent demonstrations of error correction below the surface-code threshold bring scalable QEC closer to practice~\cite{Acharya2025}, making the classical task of turning syndromes into recovery decisions increasingly consequential. Error degeneracy and complex check connectivity complicate this task. Existing approaches include minimum-weight perfect matching and union-find for topological codes~\cite{10.1063/1.1499754,Delfosse2021almostlineartime,Higgott2025sparseblossom}, belief propagation with ordered-statistics post-processing for quantum low-density parity-check (qLDPC) codes~\cite{PhysRevResearch.2.043423,Panteleev2021degeneratequantum,PRXQuantum.2.040101,2016985.2016993}, and tensor-network approximations to maximum-likelihood decoding~\cite{PhysRevA.90.032326,PhysRevLett.127.040507,PRXQuantum.5.040303}.

Neural decoders offer a complementary approach by learning error statistics from data. Probabilistic models, feedforward classifiers, recurrent networks, and neural belief propagation have been applied to QEC~\cite{PhysRevLett.119.030501,Varsamopoulos_2018,Baireuther2018machinelearning,PhysRevLett.122.200501}. Scalable architectures exploit the spatial structure of topological codes~\cite{PhysRevResearch.2.033399,PhysRevLett.128.080505}, while graph neural networks, neural message-passing, and transformer-based models extend neural decoding to more complex syndrome data and qLDPC codes~\cite{PhysRevResearch.7.023181,vaswani2023attentionneed,Bausch2024,Hu2026NeuralTriage}. Generative autoregressive decoding learns the joint distribution of syndromes and logical coordinates and infers logical labels from an observed syndrome~\cite{cao2025generativedecodingquantumerrorcorrecting}. This progress raises a design question: how should decoder memory grow with code geometry and physical noise while maintaining predictive accuracy?

In this work, we derive the geometric and noise scaling of mutual information between blocks of the joint syndrome--logical distribution for fixed finite Calderbank--Shor--Steane (CSS) codes in the low-noise regime. For bit-flip noise, the leading coefficient separates into a syndrome crossing count set by cut geometry and a correction from the chosen logical representatives. The crossing count grows with boundary length in toric and 2D color codes. The leading noise dependence is $p\log_2(1/p)$; for independent Pauli noise, the corresponding coefficient for spatial syndrome cuts is a channel-weighted count of crossing faults. We test these predictions numerically using exact and Monte Carlo information calculations for toric codes~\cite{KITAEV20032,10.1063/1.1499754}, 2D color codes~\cite{PhysRevLett.97.180501,PRXQuantum.2.020341}, and bivariate-bicycle (BB) codes~\cite{Bravyi2024,PRXQuantum.6.010306,PhysRevLett.134.090602}. We then use the geometric and noise scaling laws to predict and choose the hidden width of recurrent neural network (RNN) generative decoders. Calibrating the width relations on smaller instances and selected noise rates lets us identify RNN widths that maintain high generative-modeling performance as code size and noise rate vary.

\begin{figure}[!t]
\centering
\includegraphics[width=\columnwidth]{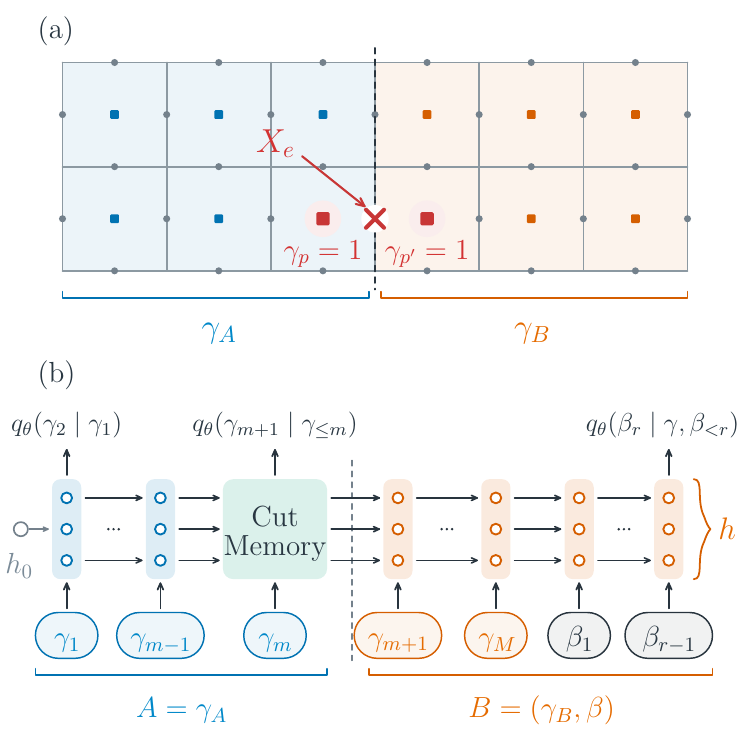}
\caption{Code syndromes and recurrent memory. (a) A single $X$ error on an edge excites adjacent plaquettes in different syndrome blocks; periodic boundaries are omitted. (b) The binary sequence $(\gamma,\beta)$ comprises logical labels $\beta_j$, identifying the logical error class, and syndrome bits $\gamma_j$, indicating violated parity checks. At step $t$, the RNN decoder receives $s_t$, updates its hidden state $\mathbf h_t$, and predicts $s_{t+1}$. The initial state $\mathbf h_0$ is fixed.}
\label{fig:framework}
\end{figure}

\section{Generative Modeling of QECC}
A decoder infers the logical error class, labeled by binary coordinates $\beta$, from the syndrome $\gamma$ of violated parity checks. Errors that differ by a stabilizer have the same logical effect. For a CSS code~\cite{PhysRevA.54.1098,PhysRevLett.77.793} with $N$ physical qubits, independent bit flips form a pattern $e\in\mathbb F_2^N$ with $\Pr(e_i=1)=p$. The observations are $\gamma=H_Ze\in\mathbb F_2^M$ and $\beta=M_\beta e\in\mathbb F_2^r$,
where $H_Z\in\mathbb F_2^{M\times N}$ is the $Z$-check matrix and $M_\beta\in\mathbb F_2^{r\times N}$ has rows representing the $r$ selected logical $Z$ operators. All arithmetic is modulo two. Sampling physical errors gives the joint distribution $P_{N,p}(\beta,\gamma)$. Because a single error can flip several checks, it can link observations across a partition [Fig.~\ref{fig:framework}(a)]. The construction also applies to other error types such as Pauli errors.

\begingroup
For a given syndrome, maximum-likelihood decoding chooses the logical class with the largest conditional probability $P(\beta\mid\gamma)$. Generative decoding approximates this inference by learning the joint distribution from sampled errors~\cite{cao2025generativedecodingquantumerrorcorrecting}. Define the ordered binary sequence $\mathbf{s}=(s_1,\ldots,s_T)=(\gamma,\beta)$, where $T=M+r$ counts the $M$ ordered syndrome bits $\gamma=(\gamma_1,\ldots,\gamma_M)$ and $r$ logical-label bits $\beta=(\beta_1,\ldots,\beta_r)$, with the factorization
\begin{equation}
q_\theta(\beta,\gamma)=q_\theta(\mathbf{s})
=\prod_{u=1}^{T}q_\theta(s_u\mid\mathbf{s}_{<u}),
\end{equation}
where $\mathbf{s}_{<u}=(s_1,\ldots,s_{u-1})$ and the empty prefix is fixed. Training minimizes $\mathcal L=-\mathbb E_P\log_2q_\theta(\mathbf{s})$. For an observed syndrome, the decoding objective is $\hat\beta=\arg\max_\beta q_\theta(\beta,\gamma)$.
\par\endgroup

\section{Geometric and Noise Scaling of Mutual Information}
Information-bottleneck ideas~\cite{tishby2000informationbottleneckmethod} and analyses of neural memory and quantum-state representations~\cite{NEURIPS2025_c9da56ad,lu2026informationtheoreticscalinglawsneural,pmlr-v37-germain15,PhysRevLett.122.080602} identify cross-cut information as a constraint on sequential models. For QEC distributions, the situation is more complicated and we analyze this information from physical fault responses, making its geometric and noise dependence explicit. \begingroup
A cut after coordinate $t$ of the ordered sequence defines $A_t=\mathbf{s}_{\leq t}$ and $B_t=\mathbf{s}_{>t}$, with $1\leq t<T$. The mutual information
\begin{equation}
I(A_t:B_t)=\HH(B_t)-\HH(B_t\mid A_t)
\end{equation}
quantifies the reduction in suffix uncertainty supplied by the prefix. For a spatial syndrome partition $\gamma=(\gamma_A,\gamma_B)$, placing the cut immediately after the first syndrome block $\gamma_A$ (at $t=|\gamma_A|$) gives $A=\gamma_A$ and $B=(\gamma_B,\beta)$. Below, $A,B$ denote the two blocks at this specified cut unless a general cut position $t$ is written explicitly. Here $\HH$ is the Shannon entropy under the target joint distribution $P_{N,p}(\beta,\gamma)$. An autoregressive representation carries prefix information into later predictions through its hidden state [Fig.~\ref{fig:framework}(b)].
\par\endgroup

We consider independent Pauli errors on a finite CSS code. Each physical qubit undergoes an \(X\), \(Y\), or \(Z\) error with probability \(w_Xp\), \(w_Yp\), or \(w_Zp\), respectively, and remains unchanged with probability \(1-p\). Here \(p\) is the total physical error probability, and the nonnegative channel weights satisfy \(w_X+w_Y+w_Z=1\). Bit-flip noise corresponds to \((w_X,w_Y,w_Z)=(1,0,0)\), and depolarizing noise to \((1/3,1/3,1/3)\).
\begingroup

\begin{theorem}\label{thm:mi}
For the independent Pauli noise model defined above, with channel weights independent of \(p\), let $\ell=\log_2(1/p)$. The mutual information between observation blocks \(A\) and \(B\) has the low-noise expansion
\begin{equation}
I(A:B)=C_gp\ell+C_1p+C_2p^2\ell+C_3p^2+O(p^3\ell),
\label{eq:secondorder}
\end{equation}
\end{theorem}
\par\endgroup

\begin{proof}[Proof sketch]
\renewcommand{\qedsymbol}{}
We give the argument under independent bit flips; the weighted Pauli case is derived in the Supplemental Material~\cite{SM}. Group physical errors by their observed responses. For a fixed code and cut, the prefix and suffix are binary linear functions of the error pattern, $A=M_Ae$ and $B=M_Be$.  A particular pattern of weight $k$ has probability $p^k(1-p)^{N-k}$. Patterns with at most two errors therefore determine the observation probabilities through second order. Before computing the entropy, all patterns with the same output must be combined, including those with vanishing responses.

\begingroup
A single error generates a rare output whose entropy contains a $p\log_2(1/p)$ term. In $I(A:B)=\HH(A)+\HH(B)-\HH(A,B)$, the leading contributions from errors visible on only one side cancel, while each error visible on both sides contributes one unit to $C_g$. Error pairs can cancel, reproduce single-error responses, or generate new outputs, thereby modifying the probabilities of existing outputs and introducing outputs absent at first order. Expanding the three entropies after grouping equal responses gives the $p$, $p^2\log_2(1/p)$, and $p^2$ terms in Eq.~\eqref{eq:secondorder}.  The Supplemental Material~\cite{SM} gives the counting procedure and coefficient formulas. The expansion is taken at fixed finite code size.
\end{proof}
\par\endgroup

\begingroup
\begingroup
For independent bit-flip noise, this crossing count depends on the code, cut, and selected logical representatives. At the specified cut, it separates as
\begin{equation}
C_g=B_\gamma+\Delta_\beta,
\label{eq:coefficient-decomposition}
\end{equation}
where $B_\gamma=\#\{j:\gamma_A(\epsilon_j)\ne0,\ \gamma_B(\epsilon_j)\ne0\}$ and $\epsilon_j$ is a single flip at site $j$. 
\[
\Delta_\beta=\#\{j:\gamma_A(\epsilon_j)\ne0,\ \gamma_B(\epsilon_j)=0,
\ \beta(\epsilon_j)\ne0\}.
\]
In each case, the two counts are disjoint: $B_\gamma$ counts syndrome-crossing faults, and $\Delta_\beta$ counts additional shared responses due to the logical register.
\par\endgroup

For the bit-flip geometric syndrome cuts, the toric and triangular 2D color codes satisfy $B_\gamma=2L$ and $B_\gamma=6d-26-(-1)^{(d-1)/2}$ (odd $d\ge 7$), respectively. For BB codes ($n=18,36,54,60,72$) cut after $\lfloor M/2\rfloor$ syndrome tokens, $(B_\gamma,\Delta_\beta)$ equals $(14,1)$, $(17,6)$, $(23,8)$, $(40,5)$, and $(60,6)$.
\par\endgroup

The same cross-cut counting argument extends to independent Pauli channels. Here we partition both syndrome sectors between the two sides, defining $A=(\gamma_{X,L},\gamma_{Z,L})$ and $B=(\gamma_{X,R},\gamma_{Z,R})$, where $\gamma_X=H_Xz$ and $\gamma_Z=H_Zx$. For site-independent errors with probabilities $(p_X,p_Y,p_Z)=p(w_X,w_Y,w_Z)$, with nonnegative weights summing to unity, the leading low-noise coefficient is
\begin{equation}
C_g(\mathbf w)=\sum_{\sigma=X,Y,Z}w_\sigma N_\sigma,
\label{eq:pauli-acut}
\end{equation}
where $N_\sigma$ counts physical sites at which a single $\sigma$ fault changes both $A$ and $B$. These counts depend on the chosen partition of both syndrome sectors.

\begin{figure}[!htbp]
\includegraphics[width=\columnwidth]{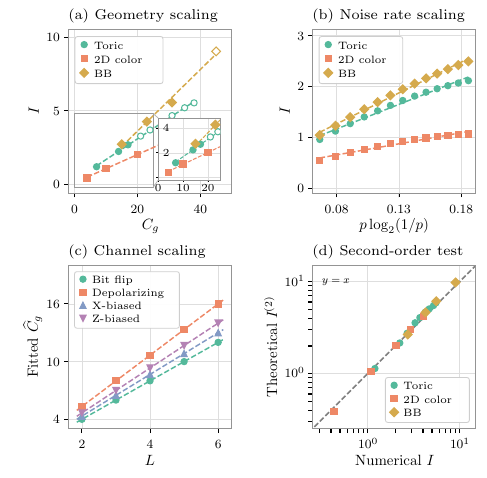}
\caption{Predictive information and its low-noise expansion. (a) Mutual information $I(A:B)$ versus the geometric coefficient $C_g$ at $p=0.05$. Circles, squares, and diamonds denote toric, triangular 2D color, and BB codes, respectively. Filled and open symbols denote exact values and numerical estimates, respectively. The inset enlarges the boxed region at small $C_g$. (b) Mutual information versus $p\log_2(1/p)$ for toric $L=4$, triangular 2D color $d=5$, and BB18, with 13 noise rates per instance. Dashed lines in (a) and (b) are free-intercept linear fits. (c) Leading coefficients fitted from numerically calculated mutual information versus the periodic length $L$ for toric code. Dashed lines show the response-count predictions $C_g=2(1+w_Y)L$. (d) Second-order predictions compared with numerical mutual information. The dashed line indicates $y=x$.}

\label{fig:information}
\end{figure}

\begingroup
\section{Numerical Tests of Mutual-Information Scaling}
\begingroup
For the bit-flip comparisons, we choose a nearly balanced syndrome partition for each code and evaluate $I(\gamma_A:(\gamma_B,\beta))$ at that cut, retaining the logical representatives used in training.
\par\endgroup
Figure~\ref{fig:information} tests the geometric, noise-rate, and channel dependence of the predictive information, together with the second-order expansion.

\begingroup
Figure~\ref{fig:information}(a) compares numerical information with $C_g$ at $p=0.05$. The free-intercept fits give $R^2$ values of $0.9989$, \(0.9973\), and $0.9914$ for toric, triangular color, and BB, respectively. 
Figure~\ref{fig:information}(b) gives the corresponding noise scans at fixed size over 13 rates from $0.01$ to $0.04$. Their $R^2$ values are $0.9864$, $0.9694$, and $0.9949$ in the same order. Small-instance values are evaluated by exact Fourier transform, whereas larger instances use Monte Carlo estimates with pointwise asymptotic 99\% confidence intervals (smaller than the symbol size). The BB60 information estimate combines exact marginal entropies with an independently bounded joint entropy.
\par\endgroup
Figure~\ref{fig:information}(c) shows the leading coefficients fitted from numerically calculated mutual information for toric code, with $L=2,\ldots,6$. Their dependence on the periodic length $L$ follows the weighted response-count prediction $C_g=(2w_X+4w_Y+2w_Z)L=2(1+w_Y)L$. The predicted slopes are $2$, $8/3$, $13/6$, and $7/3$ for bit-flip, depolarizing, X-biased, and Z-biased noise, respectively.

Figure~\ref{fig:information}(d) compares the second-order prediction with numerical $I(A:B)$ at $p=0.05$ for the code instances with numerical information estimates. The coefficients are obtained from error-response counting, independently of these numerical information values. 

\par\endgroup

\section{Application of QECC Scaling Law to Neural Decoder Design}
\begingroup
An autoregressive RNN QEC decoder processes the ordered sequence $\mathbf{s}$ defined above through
\begin{align}
\mathbf h_t &= F_\theta(\mathbf h_{t-1},s_t),\\
q_\theta(s_{t+1}\mid\mathbf{s}_{\leq t})&= G_\theta(\mathbf h_t),
\end{align}
where $\mathbf h_0$ is fixed and $G_\theta(\mathbf h_t)$ is a normalized distribution over the next symbol. Each input $s_t$ is one syndrome or logical-label bit in the specified ordering.  At a cut $t$, $\mathbf h_t=f(A_t)$ carries prefix information used to predict $B_t$, so $q(B_t\mid A_t)=q(B_t\mid\mathbf h_t)$. The hidden state $\mathbf h_t$ has $h$ components, so $h$ denotes the recurrent hidden width.
\par\endgroup

A state of width $h$ with at most $b$ bits per component has at most
$2^{bh}$ possible values.
 This memory must include all prefix-dependent storage, including any separately retained logical coordinates.
Combining the recurrent-memory bound with the leading mutual-information term yields the following theorem.
\begin{theorem}\label{thm:width}
For an RNN quantum error decoder, the required recurrent hidden width $h$ satisfies
\begin{equation}
h\geq C C_g\,p\log_2(1/p),
\label{eq:bound}
\end{equation}
where $C$ is a positive constant.
\end{theorem}
The constant $C$ converts information demand into hidden width, connecting recurrent memory to the geometric coefficient and the leading noise dependence. The Supplemental Material~\cite{SM} gives the derivation.

Theorem~\ref{thm:width} identifies the geometric coefficient $C_g$ and the noise dependence $p\log_2(1/p)$ as physical variables for choosing recurrent memory. To turn these variables into an RNN design rule, we calibrate their relation to the hidden widths that achieve the chosen performance criterion, then use that relation to predict candidate widths for larger code instances and new noise rates.

We train a single-layer RNN~\cite{cho2014learningphraserepresentationsusing} on the joint syndrome--logical distribution. For a model $q_h$ of hidden width $h$, the excess negative log-likelihood is
\begin{equation}
\Delta_h=\mathbb E_P[-\log_2q_h(\mathbf{s})]-\HH(P),
\label{eq:reference}
\end{equation}
where
\begin{equation}
\HH(P)=-\sum_{\mathbf{s}}P(\mathbf{s})\log_2P(\mathbf{s})
\label{eq:target-entropy}
\end{equation}
is the Shannon entropy of the target distribution. The fixed-noise width comparison uses the recorded reference-gap widths for toric codes and the smallest recorded widths meeting a $0.8$-bit reference-gap tolerance for triangular codes. The BB sweep uses an entropy-calibrated $0.8$-bit tolerance at the 25,000-step endpoint.

\begin{figure}[!htbp]
\centering
\includegraphics[width=\columnwidth]{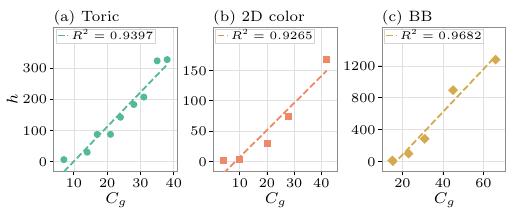}
\caption{Geometric scaling of recurrent width at fixed bit-flip probability $p=0.05$. Hidden width $h$ is plotted against the geometric coefficient $C_g$ for (a) toric, (b) triangular 2D color, and (c) BB codes. Symbols show the reported widths. The dashed lines are linear fits to the plotted widths with a free intercept.}
\label{fig:diagnostics}
\end{figure}

For width selection across code geometries at fixed bit-flip probability $p=0.05$, we use the geometric design relation
\begin{equation}
h=aC_g+c.
\label{eq:affine}
\end{equation}
\begingroup
The predictor is the coefficient of the specified cut with the training order and logical representatives. The three family-wise fits in Fig.~\ref{fig:diagnostics} give $R^2$ values of $0.9397$, \(0.9265\), and $0.9682$, respectively.

\par\endgroup

\begin{figure}[!b]
\centering
\includegraphics[width=\columnwidth]{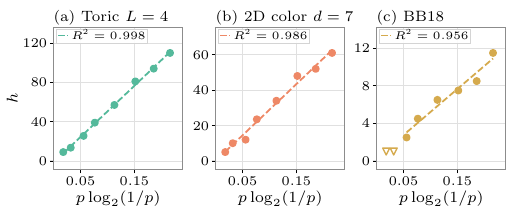}
\caption{Noise-rate scaling of recurrent width at fixed geometry. Hidden width $h$ is plotted against $p\log_2(1/p)$ for (a) the toric code with $L=4$, (b) the triangular color code with $d=7$, and (c) BB18. The code instance, logical representatives, and cut are held fixed within each panel. Circles indicate width-search interval midpoints. Open triangles denote the tested width-one BB18 points, shown separately from its fit. Dashed lines are free-intercept linear fits.}
\label{fig:noise-width}
\end{figure}

\begingroup
To test whether Eq.~\eqref{eq:affine} extrapolates to larger codes, we fit the toric relation on $L=3,\ldots,8$ alone ($h\simeq8.56C_g-68.92$), which predicts $h\simeq196.5$ at $L=9$ ($C_g=31$). This agrees within $\sim 5\%$ with the measured bracket $(205,210]$ (midpoint $207.5$), supporting its use for candidate width selection.
\par\endgroup

For width selection across noise rates, the same principle applies at fixed code instance, logical representatives, and cut, so that $C_g$ remains constant as the bit-flip probability $p$ varies. We use the noise-dependent design relation
\begin{equation}
h=\alpha p\log_2(1/p)+\eta.
\label{eq:noise-affine}
\end{equation}
Widths measured at several noise rates calibrate $\alpha$ and $\eta$, enabling a candidate width to be predicted at a new rate. The fixed instances are toric $L=4$, triangular color $d=7$, and BB18. The calibrated relations in Fig.~\ref{fig:noise-width} yield $R^2=0.998$, $0.986$, and $0.956$, respectively. The measured widths are approximately affine in $p\log_2(1/p)$, with instance-dependent slopes and finite residuals.

Importantly, across our measured instances the excess loss obeys an exponential decay $\Delta_h \approx A e^{-h/h_0}$ before a finite-width cutoff (SM~\cite{SM}). Solving $\Delta_h = \tau$ yields $h_\tau = h_0(\ln A - \ln\tau)$, so changing the chosen loss tolerance $\tau$ shifts the extracted widths only logarithmically and does not alter the linear scaling trends in Figs.~\ref{fig:diagnostics} and~\ref{fig:noise-width}.

\section{Logical Decoding Benchmarks}
Having established the width scaling rules under bit-flip noise, we now benchmark toric, 2D color, and BB codes under independent depolarizing noise at $p=7.5\%$. The RNN predicts the joint logical label from both syndrome sectors. A block succeeds when all logical bits in both sectors are correct. Table~\ref{tab:depolarizing-success} gives higher RNN success estimates for the twelve instances tested. The BB instances show the largest gains, ranging from 6.9410 to 10.8970 percentage points.

\begin{table}[!htbp]
\caption{Logical-block success (\%) under independent depolarizing noise at $p=7.5\%$ with perfect syndrome measurements (top: RNN; bottom: baseline; bold marks higher). Columns correspond to $L=4,5,6,7$ (toric), $d=3,5,7,9$ (2D color), and BB18, BB36, BB54, BB60 (BB). Baselines are correlated MWPM (toric) and BP+OSD (2D color and BB). See Ref.~\cite{SM} for evaluation settings and Ref.~\cite{Muller2025RelayBP} for related algorithm comparisons.}
\label{tab:depolarizing-success}
\centering
\setlength{\tabcolsep}{3pt}
\renewcommand{\arraystretch}{1.10}
\begin{tabular*}{\columnwidth}{@{\extracolsep{\fill}}lcccc@{}}
\hline\hline
Code & $d_1$ & $d_2$ & $d_3$ & $d_4$ \\
\hline
\multirow{2}{*}{Toric code} & \textbf{94.2120} & \textbf{95.3350} & \textbf{96.4840} & \textbf{98.4410} \\
\cline{2-5}
 & 91.2810 & 94.8740 & 96.4660 & 97.9125 \\
\hline
\multirow{2}{*}{2D color code} & \textbf{92.9135} & \textbf{96.4896} & \textbf{98.0765} & \textbf{98.8730} \\
\cline{2-5}
 & 88.5829 & 95.5319 & 97.1625 & 98.0185 \\
\hline
\multirow{2}{*}{BB code} & \textbf{84.4572} & \textbf{87.7190} & \textbf{90.8580} & \textbf{85.0670} \\
\cline{2-5}
 & 74.4401 & 78.9440 & 83.9170 & 74.1700 \\
\hline\hline
\end{tabular*}
\end{table}

\section{Controlling Scaling Laws via Syndrome and Logical Qubit Representations}
\begin{figure}[!htbp]
\centering
\includegraphics[width=\columnwidth]{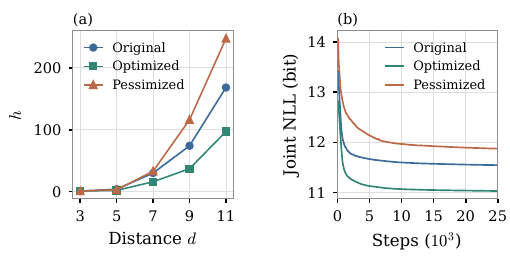}
\caption{Syndrome representation and required width for triangular color codes. (a) Minimum required hidden width $h$ versus code distance $d$. (b) Validation joint NLL for the original, optimized, and pessimized sequences at $d=7$ and $h=16$, each trained for 25,000 steps.}
\label{fig:order-width}
\end{figure}

For a fixed QEC code, changing the serialized syndrome order alters fault-induced correlations across recurrent cuts and thus the hidden-state memory required, providing a mechanism to control neural decoder scaling laws via the sequence maximum $C_g^{\max}$ (defined in SM~\cite{SM}). For instance, on the $L\times L$ toric code, spatially local original and optimized orderings maintain area-law scaling $C_g^{\max}=\Theta(L)$, whereas a pessimized representation reaches volume-law scaling $C_g^{\max}=2L^2=\Theta(L^2)$ (SM~\cite{SM}). To test the operational impact on neural decoding, we compare the original, optimized, and pessimized representations on the triangular 2D color code. Figure~\ref{fig:order-width}(a) shows that the optimized representation consistently lowers the minimum passing width for $d=5,7,9,11$, whereas the pessimized construction requires larger widths than the original.

Beyond reducing the required hidden width and hence the number of trainable parameters, the optimized sequence representation also facilitates neural decoder optimization. At matched $d=7$ and $h=16$, the original, optimized, and pessimized sequences yield validation joint NLLs of 11.5460, 11.0302, and 11.8740 bits per sample, respectively, at 25,000 steps [Fig.~\ref{fig:order-width}(b)]. The optimized representation thus achieves better decoding-model performance at a fixed parameter and training budget, while requiring fewer parameters to satisfy the training criterion. Together, these results demonstrate that sequence representation provides a physically motivated means of improving both the parameter efficiency and trainability of neural decoders, without modifying the underlying quantum error correction code. The cut convention for Fig.~\ref{fig:diagnostics} and the sequence maximum used here are defined in the Supplemental Material~\cite{SM}.

\section{Discussion and Outlook}
For CSS codes, we derived a low-noise scaling law that links cross-cut mutual information to code geometry, system size, and noise. Its leading coefficient is a channel-weighted count of faults affecting both sides of a cut. Exact and Monte Carlo calculations tested the geometric and noise dependence across toric, 2D color, and BB codes at different sizes and noise rates. We then used these relations to calibrate RNN hidden widths on measured instances and to select candidate widths for larger codes and other noise rates. The benchmarks in Table~\ref{tab:depolarizing-success} demonstrate the capability of the resulting RNN decoders across three code families under depolarizing noise. We further show the power of the syndrome representation in controlling the scaling laws, leading to more efficient design and optimization of the neural QEC decoder.

Future directions include generalizing the fault-response analysis to broader quantum low-density parity-check (qLDPC) code families beyond the BB instances studied here and assessing its use for other neural decoder architectures. Optimizing sequence order and logical-label representatives could reveal how different architectures use cross-cut predictive information. Repeated syndrome extraction and circuit-level noise create fault correlations across space and time~\cite{10.1063/1.1499754,PhysRevA.86.032324,PhysRevX.13.031007}, motivating an extension of the response-counting framework to space-time observations. More broadly, the scaling laws provide a foundation for neural QEC decoders across diverse code families, noise models, and measurement settings.

\section*{Data Availability}
The data and code that support the findings of this study are available from the corresponding author upon reasonable request.

\begin{acknowledgments}
DL acknowledges support from the Beijing Major Science and Technology Project under Contract No. Z251100008125036.
\end{acknowledgments}

\bibliography{bib.bib}

\end{document}


\raggedbottom
\title{Supplemental Material for ``Scaling Laws for Neural Quantum Error Decoding''}

\author{Zhai Wang}
\affiliation{Department of Physics, Tsinghua University, Beijing 100084, China}

\author{Muchun Yang}
\affiliation{Department of Physics, Tsinghua University, Beijing 100084, China}

\author{Boyu Jin}
\affiliation{Zhejiang University, Hangzhou, China}

\author{Di Luo}
\thanks{diluo@tsinghua.edu.cn}
\affiliation{Department of Physics, Tsinghua University, Beijing 100084, China}
\affiliation{C.N. Yang Institute of Advanced Study, Tsinghua University, Beijing 100084, China}

\date{\today}
\maketitle

\Needspace{12\baselineskip}
\section{Observables, Low-Noise Expansion, and Geometric Cuts}\label{sec:expansion}

\Needspace{7\baselineskip}
\subsection{Syndrome--logical observables}
Throughout this section, all binary vector and matrix arithmetic is over $\mathbb F_2$ (modulo $2$), and $|v|$ denotes the Hamming weight of a binary vector $v$. For a fixed Calderbank--Shor--Steane (CSS) code on $N$ physical qubits under independent bit-flip noise, a physical error pattern $e\in\mathbb F_2^N$ occurs with probability $P(e)=p^{|e|}(1-p)^{N-|e|}$. Let $H_Z\in\mathbb F_2^{M\times N}$ be the $Z$-check matrix and $M_\beta\in\mathbb F_2^{r\times N}$ be the binary matrix whose rows represent the $r$ selected logical $Z$ operators; these produce the syndrome $\gamma=H_Ze\in\mathbb F_2^M$ and logical coordinates $\beta=M_\beta e\in\mathbb F_2^r$. Partitioning the rows of $H_Z$ into prefix and suffix blocks $H_{Z,A}\in\mathbb F_2^{m_A\times N}$ and $H_{Z,B}\in\mathbb F_2^{m_B\times N}$ ($m_A+m_B=M$) splits the ordered syndrome into $\gamma_A=H_{Z,A}e\in\mathbb F_2^{m_A}$ and $\gamma_B=H_{Z,B}e\in\mathbb F_2^{m_B}$. Placing the cut after $\gamma_A$ in the syndrome-first sequence $(\gamma_A,\gamma_B,\beta)$ defines
\begin{align}
 A&=\gamma_A,\qquad B=(\gamma_B,\beta),\nonumber\\
 I(A:B)&=I(\gamma_A:(\gamma_B,\beta)).
 \label{eq:s-observable}
\end{align}
For independent Pauli channels, we represent a physical error configuration by the binary symplectic vector $\mathbf e=(e_x,e_z)\in\mathbb F_2^{2N}$, where $e_x,e_z\in\mathbb F_2^N$ indicate the $X$- and $Z$-error components on the $N$ qubits (a $Y$ fault on qubit $j$ has $e_{x,j}=e_{z,j}=1$). With $X$- and $Z$-check matrices $H_X\in\mathbb F_2^{M_X\times N}$ and $H_Z\in\mathbb F_2^{M_Z\times N}$, the two syndrome sectors are $\gamma_X=H_Xe_z$ and $\gamma_Z=H_Ze_x$, and each spatial side contains checks from both sectors.

\Needspace{7\baselineskip}
\subsection{Proof of Theorem~1 for independent Pauli channels}
We derive Theorem~1 and Eq.~(7) of the main text directly for independent single-qubit Pauli errors with site probabilities $(1-p,w_Xp,w_Yp,w_Zp)$ for $I,X,Y,Z$, where the channel weight vector $\mathbf w=(w_X,w_Y,w_Z)$ satisfies $w_\sigma\ge 0$, $w_X+w_Y+w_Z=1$, and remains fixed as $p\to 0$; independent bit flips correspond to $\mathbf w=(1,0,0)$. Let $A=M_A\mathbf e\in\mathbb F_2^{d_A}$, $B=M_B\mathbf e\in\mathbb F_2^{d_B}$, and $(A,B)=M_{(A,B)}\mathbf e\in\mathbb F_2^{d_{(A,B)}}$ be fixed binary linear observables of $\mathbf e=(e_x,e_z)\in\mathbb F_2^{2N}$, where $d_A$ and $d_B$ denote the numbers of output bits in $A$ and $B$ (with $d_{(A,B)}=d_A+d_B$), $M_A\in\mathbb F_2^{d_A\times 2N}$, $M_B\in\mathbb F_2^{d_B\times 2N}$, and $M_{(A,B)}=\bigl[\begin{smallmatrix}M_A\\ M_B\end{smallmatrix}\bigr]\in\mathbb F_2^{d_{(A,B)}\times 2N}$. In particular, the bit-flip observable in Eq.~\eqref{eq:s-observable} corresponds to $M_A=[H_{Z,A}\;\;0]$ and $M_B=\bigl[\begin{smallmatrix}H_{Z,B} & 0\\ M_\beta & 0\end{smallmatrix}\bigr]$ (with $e_z=0$ and $e_x=e$), whereas the two-sector spatial Pauli observable in Sec.~\ref{sec:estimators}\,B corresponds to $M_A=\bigl[\begin{smallmatrix}0 & H_{X,L}\\ H_{Z,L} & 0\end{smallmatrix}\bigr]$ and $M_B=\bigl[\begin{smallmatrix}0 & H_{X,R}\\ H_{Z,R} & 0\end{smallmatrix}\bigr]$. Write the single-site fault vectors in $\mathbb F_2^{2N}$ as $\mathbf e_{j,X}=(\epsilon_j,0)$, $\mathbf e_{j,Y}=(\epsilon_j,\epsilon_j)$, and $\mathbf e_{j,Z}=(0,\epsilon_j)$, where $\epsilon_j\in\mathbb F_2^N$ is the $j$th standard basis vector.

\paragraph{Step 1: Low-noise output probabilities.}
For each $V\in\{A,B,(A,B)\}$ with observation matrix $M_V\in\mathbb F_2^{d_V\times 2N}$ and single-fault response $v_{j,\sigma}^V=M_V \mathbf e_{j,\sigma}\in\mathbb F_2^{d_V}$, define the grouped single- and two-fault weights for any outcome $v\in\mathbb F_2^{d_V}$ by
\begin{align}
 W_1^V(v)&=\sum_{j=1}^N\sum_{\sigma\in\{X,Y,Z\}}w_\sigma\,\mathbf 1_{v_{j,\sigma}^V=v},\\
 W_2^V(v)&=\sum_{1\le i<j\le N}\sum_{\sigma,\sigma'\in\{X,Y,Z\}}w_\sigma w_{\sigma'}\,\mathbf 1_{v_{i,\sigma}^V\oplus v_{j,\sigma'}^V=v},
\end{align}
where $\mathbf 1_{\{\cdot\}}$ denotes the indicator function and $\oplus$ denotes bitwise addition over $\mathbb F_2$. Different sites are independent, whereas Pauli types at a single site are mutually exclusive (a $Y$ fault counts as one error). A specified one-fault configuration has probability $w_\sigma p(1-p)^{N-1}=w_\sigma p - (N-1)w_\sigma p^2 + O(p^3)$, and a specified two-fault configuration on distinct sites has probability $w_\sigma w_{\sigma'} p^2(1-p)^{N-2}=w_\sigma w_{\sigma'} p^2 + O(p^3)$. Configurations with three or more faulty sites have total probability $O(p^3)$. Grouping all error configurations that produce the same nonzero output $v\ne 0$ therefore yields
\begin{equation}
 P_V(v)=W_1^V(v)p+\bigl[W_2^V(v)-(N-1)W_1^V(v)\bigr]p^2+O(p^3).
 \label{eq:s-weighted-prob}
\end{equation}
Partition the nonzero outcomes reachable by at most two faults into
\[
 S_1^V=\{v\ne 0:W_1^V(v)>0\},\qquad
 S_2^V=\{v\ne 0:W_1^V(v)=0,\,W_2^V(v)>0\}.
\]
Writing $a_v=W_1^V(v)$ and $b_v=W_2^V(v)-(N-1)W_1^V(v)$ for $v\in S_1^V$, and $c_v=W_2^V(v)$ for $v\in S_2^V$ (suppressing the index $V$ on $a_v,b_v,c_v$), we have $P_V(v)=a_vp+b_vp^2+O(p^3)$ on $S_1^V$, $P_V(v)=c_vp^2+O(p^3)$ on $S_2^V$, and $P_V(v)=O(p^3)$ for any remaining nonzero output requiring at least three faults. Defining the total nonzero single-fault weight $r_V=\sum_{v\in S_1^V}a_v$, probability normalization gives the zero-output probability (which absorbs invisible single faults and cancelling pairs)
\begin{equation}
 P_V(0)=1-r_Vp-\biggl(\sum_{v\in S_1^V}b_v+\sum_{v\in S_2^V}c_v\biggr)p^2+O(p^3).
 \label{eq:s-zero-prob}
\end{equation}

\paragraph{Step 2: Term-by-term entropy expansion.}
Let $\ell=\log_2(1/p)$ and expand $-P_V(v)\log_2 P_V(v)$ separately for each output class at fixed finite code size:
\begin{itemize}
\item \emph{Zero output ($v=0$).} Using $-(1-x)\log_2(1-x)=\bigl(x-x^2/2\bigr)/\ln 2 + O(x^3)$ with $x=1-P_V(0)$ from Eq.~\eqref{eq:s-zero-prob}, we obtain
\begin{equation}
 -P_V(0)\log_2 P_V(0)=\frac{r_V}{\ln 2}\,p+\frac{\sum_{S_1^V}b_v+\sum_{S_2^V}c_v-r_V^2/2}{\ln 2}\,p^2+O(p^3).
\end{equation}
\item \emph{Single-fault class ($v\in S_1^V$).} Since $a_v>0$, writing $\log_2 P_V(v)=-\ell+\log_2 a_v+\frac{b_v}{a_v\ln 2}p+O(p^2)$ gives
\begin{equation}
 -P_V(v)\log_2 P_V(v)=a_v p\ell-(a_v\log_2 a_v)p+b_v p^2\ell-\biggl(b_v\log_2 a_v+\frac{b_v}{\ln 2}\biggr)p^2+O(p^3\ell).
\end{equation}
\item \emph{Two-fault-only class ($v\in S_2^V$).} Since $c_v>0$, writing $\log_2 P_V(v)=-2\ell+\log_2 c_v+O(p)$ gives
\begin{equation}
 -P_V(v)\log_2 P_V(v)=2c_v p^2\ell-(c_v\log_2 c_v)p^2+O(p^3\ell).
\end{equation}
\item \emph{Higher-weight outcomes ($v\notin\{0\}\cup S_1^V\cup S_2^V$).} Because the output alphabet is fixed and finite and each such outcome has $P_V(v)=O(p^3)$, their combined entropy contribution is $O(p^3\ell)$.
\end{itemize}
Summing these four contributions, the $+\bigl(\sum_{S_1^V}b_v\bigr)p^2/\ln 2$ term from $v=0$ cancels the $-\bigl(\sum_{S_1^V}b_v\bigr)p^2/\ln 2$ term from $S_1^V$, yielding
\begin{equation}
 \HH(V)=r_Vp\ell+\eta_Vp+\tau_Vp^2\ell+\nu_Vp^2+O(p^3\ell),
 \label{eq:s-entropy-expansion}
\end{equation}
with
\begin{align}
 \eta_V&=\frac{r_V}{\ln 2}-\sum_{v\in S_1^V}a_v\log_2 a_v,\qquad
 \tau_V=\sum_{v\in S_1^V}b_v+2\sum_{v\in S_2^V}c_v,\\
 \nu_V&=-\sum_{v\in S_1^V}b_v\log_2 a_v-\sum_{v\in S_2^V}c_v\log_2 c_v+\frac{\sum_{v\in S_2^V}c_v-r_V^2/2}{\ln 2}.
\end{align}

\paragraph{Step 3: Mutual-information expansion and leading coefficient.}
Using $I(A:B)=\HH(A)+\HH(B)-\HH(A,B)$ and applying the linear combination $\mathcal D f=f_A+f_B-f_{(A,B)}$ (for any quantity $f_V$ indexed by $V\in\{A,B,(A,B)\}$) to Eq.~\eqref{eq:s-entropy-expansion} yields
\begin{equation}
 I(A:B)=C_gp\ell+C_1p+C_2p^2\ell+C_3p^2+O(p^3\ell),
 \label{eq:s-mi-expansion}
\end{equation}
with $C_g=\mathcal D r$, $C_1=\mathcal D\eta$, $C_2=\mathcal D\tau$, and $C_3=\mathcal D\nu$, proving Theorem~1 at fixed finite code size (including channels with zero weights). Because grouping equal nonzero single-fault responses preserves their total weight,
\[
 r_V=\sum_{v\in S_1^V}W_1^V(v)=\sum_{j=1}^N\sum_{\sigma\in\{X,Y,Z\}}w_\sigma\,\mathbf 1_{v_{j,\sigma}^V\ne 0}.
\]
Because $M_{(A,B)}\mathbf e_{j,\sigma}\ne 0$ if and only if at least one of $M_A\mathbf e_{j,\sigma},M_B\mathbf e_{j,\sigma}$ is nonzero, the indicator identity $\mathbf 1_{M_A \mathbf e_{j,\sigma}\ne 0}+\mathbf 1_{M_B \mathbf e_{j,\sigma}\ne 0}-\mathbf 1_{M_{(A,B)} \mathbf e_{j,\sigma}\ne 0}=\mathbf 1_{M_A \mathbf e_{j,\sigma}\ne 0,\,M_B \mathbf e_{j,\sigma}\ne 0}$ holds for every single-site fault vector $\mathbf e_{j,\sigma}$. Faults visible on only one side therefore cancel identically, leaving
\begin{equation}
 C_g(\mathbf w)=r_A+r_B-r_{(A,B)}=\sum_{\sigma\in\{X,Y,Z\}}w_\sigma N_\sigma,
 \label{eq:s-pauli-cg}
\end{equation}
where $N_\sigma=\#\{j:M_A \mathbf e_{j,\sigma}\ne 0,\ M_B \mathbf e_{j,\sigma}\ne 0\}$. Notably, collisions in which distinct single faults produce the same nonzero response modify $a_v\log_2 a_v$ (and hence $C_1$ and higher-order coefficients), but never alter the leading $p\log_2(1/p)$ coefficient $C_g(\mathbf w)$. Higher-order coefficients $C_1,C_2,C_3$ depend on the grouped responses, may take either sign, and are not generally linear in $\mathbf w$.

\Needspace{7\baselineskip}
\subsection{Logical-representative dependence and mutual-information bounds}\label{sec:logical-bounds}
For the bit-flip observable $A=\gamma_A=H_{Z,A}e$ and $B=(\gamma_B,\beta)=(H_{Z,B}e,M_\beta e)$ of Eq.~\eqref{eq:s-observable}, a single bit flip $\epsilon_j\in\mathbb F_2^N$ contributes to $C_g$ when $H_{Z,A}\epsilon_j\ne 0$ and at least one of $H_{Z,B}\epsilon_j, M_\beta\epsilon_j$ is nonzero. Separating syndrome-crossing faults from those affecting only $\gamma_A$ and $\beta$ defines the disjoint counts
\begin{equation}
 B_\gamma=\#\{j:H_{Z,A}\epsilon_j\ne 0,\ H_{Z,B}\epsilon_j\ne 0\},\qquad
 \Delta_\beta=\#\{j:H_{Z,A}\epsilon_j\ne 0,\ H_{Z,B}\epsilon_j=0,\ M_\beta\epsilon_j\ne 0\},
 \label{eq:s-bgamma-deltabeta}
\end{equation}
so that $C_g=B_\gamma+\Delta_\beta$.

With $H_{Z,A}\in\mathbb F_2^{m_A\times N}$ and $H_{Z,B}\in\mathbb F_2^{m_B\times N}$ as in Sec.~\ref{sec:expansion}\,A, any stabilizer-equivalent choice of the $r$ logical operators differs from $M_\beta$ by an invertible logical basis transformation $U\in\mathbb F_2^{r\times r}$ and $\mathbb F_2$-linear combinations of $Z$ stabilizer checks from $H_{Z,A}$ and $H_{Z,B}$:
\begin{equation}
 M_\beta' = U M_\beta + K_A H_{Z,A} + K_B H_{Z,B},
\end{equation}
where the binary matrices $K_A\in\mathbb F_2^{r\times m_A}$ and $K_B\in\mathbb F_2^{r\times m_B}$ specify the stabilizer checks from $H_{Z,A}$ and $H_{Z,B}$ multiplied onto the logical representatives (with matrix and vector addition over $\mathbb F_2$). Right-multiplying by the bit-flip error vector $e\in\mathbb F_2^N$ yields the transformed logical coordinates
\begin{equation}
 \beta' = M_\beta' e = U\beta + K_A\gamma_A + K_B\gamma_B.
\end{equation}
When $K_A=0$, the map $(\gamma_B,\beta)\mapsto(\gamma_B,U\beta+K_B\gamma_B)$ is a bijection acting solely within the suffix $B$, so $I(A:B)$ is strictly invariant. For any choice of logical representatives, the chain rule gives $I(A:B)=I(\gamma_A:\gamma_B)+I(\gamma_A:\beta\mid\gamma_B)$; since $0\le I(\gamma_A:\beta\mid\gamma_B)\le\HH(\beta)\le r$ for $r$ logical bits, it follows that
\begin{equation}
 I(\gamma_A:\gamma_B)\le I(A:B)\le I(\gamma_A:\gamma_B)+r,
\end{equation}
and moving the logical coordinates $\beta$ between the prefix and suffix changes the mutual information by at most $\HH(\beta)\le r$ bits.

\Needspace{7\baselineskip}
\subsection{Geometric cut conventions}\label{sec:cuts}

\paragraph{Toric cut.}
For the periodic $L\times L$ toric code under bit-flip noise, partitioning the $Z$ plaquette checks into two half-cylinders creates two periodic interfaces of length $L$. Each interface contains $L$ physical edges shared by plaquettes on opposite sides, giving $B_\gamma=2L$.

\paragraph{Triangular 2D color cut.}
On the triangular color-code lattice of odd code distance $d$ with $m=(d-1)/2$ and spatial lattice coordinates $(x_{\rm lat},y_{\rm lat})$, the vertical cut axis at $x_{\rm lat}=0$ (bottom boundary $y_{\rm lat}=1$) separates checks with $x_{\rm lat}\le 0$ from $x_{\rm lat}>0$, and for the revised syndrome cut used in Figs.~2 and~3 we additionally move the yellow-check rows $j=\max(1,m-3),\ldots,m-1$ on the $x_{\rm lat}\le 0$ side into the suffix. Counting physical sites shared across this partition yields $B_\gamma=6d-26-(-1)^{(d-1)/2}$ for odd $d\ge 7$, with $B_\gamma=3$ for $d=3$ and $B_\gamma=7$ for $d=5$.

\paragraph{BB cut.}
For bivariate-bicycle (BB) codes, the specified syndrome cut follows the first $\lfloor M/2\rfloor$ syndrome tokens, where $M$ is the syndrome length. Unlike the planar toric and color codes, $B_\gamma$ and $\Delta_\beta$ are counted directly from Eq.~\eqref{eq:s-bgamma-deltabeta} via the support of each physical site in $H_{Z,A}$, $H_{Z,B}$, and $M_\beta$: for $N=18,36,54,60,72$ (BB18, BB36, BB54, BB60, BB72), this gives $(B_\gamma,\Delta_\beta)=(14,1)$, $(17,6)$, $(23,8)$, $(40,5)$, and $(60,6)$, respectively.

\Needspace{12\baselineskip}
\section{Mutual-Information Evaluation and Pauli-Channel Validation}\label{sec:estimators}

\Needspace{7\baselineskip}
\subsection{Exact binary Fourier evaluation and Monte Carlo estimators}
Under independent bit flips $e\in\mathbb F_2^N$, the observation maps reduce to $N$-column binary matrices $M_V\in\mathbb F_2^{d_V\times N}$ (e.g., $M_A=H_{Z,A}$, $M_B=\bigl[\begin{smallmatrix}H_{Z,B}\\ M_\beta\end{smallmatrix}\bigr]$, and $M_{(A,B)}=\bigl[\begin{smallmatrix}M_A\\ M_B\end{smallmatrix}\bigr]$). Any binary linear observation $V=M_Ve$ is in one-to-one correspondence with its reduced coordinates $v=Re$, where $R\in\mathbb F_2^{\rho\times N}$ is any independent row subset of $M_V$ of rank $\rho=\operatorname{rank}(M_V)$ (since the remaining rows of $M_V$ are $\mathbb F_2$-linear combinations of $R$), so $\HH(V)=\HH(v)$. Writing the indicator $\mathbf 1_{Re=v}=2^{-\rho}\sum_{k\in\mathbb F_2^\rho}(-1)^{k\cdot(Re\oplus v)}$ and taking the expectation over the independent Bernoulli error vector $e\in\mathbb F_2^N$ via $\mathbb E[(-1)^{u\cdot e}]=(1-2p)^{|u|}$ (with $u=R^{\mathsf T}k\in\mathbb F_2^N$) yields the exact binary Fourier representation
\begin{equation}
 P_R(v)=2^{-\rho}\!\sum_{k\in\mathbb F_2^\rho}(-1)^{k\cdot v}(1-2p)^{|R^{\mathsf T}k|},
 \label{eq:s-fourier}
\end{equation}
where $k\cdot v$ is the $\mathbb F_2$ inner product and $|R^{\mathsf T}k|$ denotes the Hamming weight. Evaluating $\HH(V)=-\sum_{v\in\mathbb F_2^\rho} P_R(v)\log_2 P_R(v)$ (with $0\log_2 0=0$) for each marginal and for the joint map yields exact mutual information up to numerical roundoff. In particular, the Fig.~2(b) noise scan uses Eq.~\eqref{eq:s-observable} on toric $L=4$, triangular color $d=5$, and BB18 over $p=0.01+0.0025j$ ($j=0,\ldots,12$), evaluated by this exact Fourier method.

For larger instances where summing over all $2^\rho$ outcomes is intractable, we draw $M_{\rm s}$ independent physical error patterns $e_1,\ldots,e_{M_{\rm s}}\in\mathbb F_2^N$ from $P(e)$, form the induced observations $v_j=M_Ve_j$ and $(a_j,b_j)=(M_Ae_j,M_Be_j)$, and evaluate the exact single-sample coset likelihood $P_V(v_j)=\Pr(M_Ve=v_j)=\sum_{e'\in\mathbb F_2^N:\,M_Ve'=v_j}P(e')$ (and analogously $P_A(a_j)$, $P_B(b_j)$, and $P_{AB}(a_j,b_j)$) via exact tensor-network or transfer-matrix contraction over the kernel coset. This yields the Monte Carlo entropy and mutual-information estimators
\begin{align}
 \widehat{\HH}(V)&=-\frac{1}{M_{\rm s}}\sum_{j=1}^{M_{\rm s}}\log_2 P_V(v_j),\\
 \widehat I(A:B)&=\frac{1}{M_{\rm s}}\sum_{j=1}^{M_{\rm s}}\log_2\frac{P_{AB}(a_j,b_j)}{P_A(a_j)P_B(b_j)}.
 \label{eq:s-mc}
\end{align}
Sampling uncertainty is estimated from sample (or block) fluctuations of the log-likelihoods, and reported error bars denote pointwise asymptotic 99\% confidence intervals.

\Needspace{7\baselineskip}
\subsection{Two-sector Pauli-channel validation}
For Fig.~2(c) of the main text, we consider periodic $L\times L$ toric lattices and partition the $X$- and $Z$-check matrices into left and right blocks $(H_{X,L},H_{X,R})$ and $(H_{Z,L},H_{Z,R})$, where the left side contains the star and plaquette checks anchored in the first $\lfloor L/2\rfloor$ columns and the right side contains the remaining columns. This defines the two-sector spatial observables $A=(H_{X,L}e_z,H_{Z,L}e_x)$ and $B=(H_{X,R}e_z,H_{Z,R}e_x)$, corresponding to $M_A,M_B$ in Sec.~\ref{sec:expansion}\,B. Each of the two periodic interfaces has length $L$. The $X$ and $Z$ crossing sets are disjoint sets of $2L$ sites each, and their union forms the $Y$ crossing set, giving
\begin{equation}
 (N_X,N_Y,N_Z)=(2L,4L,2L),\qquad C_g(\mathbf w)=2L(1+w_Y).
 \label{eq:s-pauli-toric}
\end{equation}
For $L=2,\ldots,6$ and the four Pauli channels---bit flip $(1,0,0)$, depolarizing $(1/3,1/3,1/3)$, X-biased $(5/6,1/12,1/12)$, and Z-biased $(1/12,1/6,3/4)$ in $(X,Y,Z)$ order---we evaluate low-noise mutual information over $10^{-8}\le p\le 10^{-6}$ by enumerating configurations with at most three faulty sites (whose $O(p^4\ell)$ truncation error, with $\ell=\log_2(1/p)$, is negligible in this window and agrees with exact evaluation of the full syndrome distribution at $L=2,3$) and extract the fitted estimate $\widehat C_g$ via least-squares fits to $I(A:B)/(p\ell)=C_g+C_1/\ell+C_2p+C_3p/\ell$.

\Needspace{12\baselineskip}
\section{Recurrent-Memory Bound and Operational Width Criteria}\label{sec:widths}

\Needspace{7\baselineskip}
\subsection{Proof of Theorem~2}
Consider an autoregressive RNN of hidden width $h$ and parameters $\theta$ modeling the true sequence distribution $P$ over $\mathbf s=(s_1,\ldots,s_T)\in\{0,1\}^T$ via state updates $\mathbf h_t=F_\theta(\mathbf h_{t-1},s_t)$ and readout probabilities $q_\theta(s_{t+1}\mid\mathbf s_{\le t})=[G_\theta(\mathbf h_t)]_{s_{t+1}}$, where $\mathbf s_{\le t}=(s_1,\ldots,s_t)$ and the initial state $\mathbf h_0$ is fixed. Across a cut after step $t$ partitioning $\mathbf s$ into prefix $A=\mathbf s_{\le t}$ and suffix $B=(s_{t+1},\ldots,s_T)$ with joint distribution $P_{AB}$ (and marginals $P_A, P_{\mathbf h}$), the recurrent state $\mathbf h=\mathbf h_t=f(A)$ is a deterministic function of $A$ taking values in a finite state space $\mathcal H$ of size $|\mathcal H|\le 2^{bh}$ when each hidden component stores at most $b$ bits. Write the induced full-sequence model of width $h$ as $q_h(A,B)=q_\theta(A,B)=q_A(A)q(B\mid f(A))$, with prefix marginal $q_A(A)$ and normalized conditional suffix factor $q(B\mid\mathbf h)$. Define the excess conditional log-loss across the cut as
\begin{equation}
 \delta_{\rm cut}=\mathbb E_{P_A}\KL\!\left(P(B\mid A)\Vert q(B\mid f(A))\right),
 \label{eq:s-delta-cut}
\end{equation}
assuming $q(B\mid\mathbf h)>0$ wherever $P(B\mid A)>0$ (otherwise $\delta_{\rm cut}=\infty$ and the bound is vacuous). Inserting $P(B\mid \mathbf h)$ inside the logarithm decomposes the conditional excess loss as
\begin{align}
 \delta_{\rm cut}
 &=\mathbb E_P\log_2\frac{P(B\mid A)}{P(B\mid \mathbf h)}+\mathbb E_P\log_2\frac{P(B\mid \mathbf h)}{q(B\mid \mathbf h)}\nonumber\\
 &=I(A:B\mid \mathbf h)+\mathbb E_{P_{\mathbf h}}\KL(P_{B\mid \mathbf h}\Vert q_{B\mid \mathbf h}).
 \label{eq:s-delta-decomp}
\end{align}
Because $\mathbf h=f(A)$ is deterministic, the chain rule gives $I(A:B)=I(\mathbf h:B)+I(A:B\mid \mathbf h)$. Using nonnegativity of KL divergence and $I(\mathbf h:B)\le\HH(\mathbf h)\le\log_2|\mathcal H|\le bh$ yields the exact finite-memory bound
\begin{equation}
 bh\ge I(A:B)-\delta_{\rm cut}.
 \label{eq:s-exact-bound}
\end{equation}
For a fixed code and cut with $C_g>0$, Theorem~1 gives $I(A:B)=C_gp\log_2(1/p)+O(p)$ as $p\to 0$. When the excess conditional log-loss is negligible compared with the leading mutual-information term, $\delta_{\rm cut}=o(C_gp\log_2(1/p))$, both $\delta_{\rm cut}$ and the $O(p)$ subleading terms in Eq.~\eqref{eq:s-exact-bound} can be dropped at leading order, yielding Theorem~2 ($h\ge C\,C_gp\log_2(1/p)$) at sufficiently small $p$.

For the full-sequence autoregressive model $q_h(A,B)=q_A(A)q(B\mid f(A))$ with joint negative log-likelihood $\mathrm{NLL}(h)=-\mathbb E_P[\log_2 q_h(\mathbf s)]$, the chain rule for KL divergence gives
\begin{equation}
 \Delta_h=\KL(P_{AB}\Vert q_h)=\mathrm{NLL}(h)-\HH(P)=\KL(P_A\Vert q_A)+\delta_{\rm cut}\ge\delta_{\rm cut},
 \label{eq:s-deltah}
\end{equation}
so $bh\ge I(A:B)-\Delta_h$.

\Needspace{7\baselineskip}
\subsection{RNN training protocol and operational width criteria}
All width-scaling experiments train a single-layer GRU with teacher forcing to minimize joint negative log-likelihood $-\mathbb E_P[\log_2 q_\theta(\mathbf s)]$ from a beginning-of-sequence token and zero initial state (binary tokens and the start token use eight-dimensional embeddings in the color-code runs). Optimization uses Adam with initial learning rate $0.003$, moments $(0.9,0.98)$, numerical offset $10^{-9}$, effective batch size $16{,}384$, gradient-norm clipping at $1.0$, and multiplicative decay by $0.7$ at steps $800,1800,3000,4400,7000,9000,11000,13000,20000$. All campaigns are trained for 25,000 steps; a hidden width $h$ passes when a majority over three independent random seeds meets the $\mathrm{KL}$ threshold, where $\mathrm{KL}$ denotes the excess joint log-loss $\Delta_h=\KL(P_{AB}\Vert q_h)$. Specifically, the fixed-$p$ width sweeps in Fig.~3 use $\mathrm{KL}\le 0.5$~bit for toric codes and $\mathrm{KL}\le 0.8$~bit for 2D color and BB codes, while the noise scans in Fig.~4 use $\mathrm{KL}\le 0.05$~bit for toric $L=4$, $\mathrm{KL}\le 0.2$~bit for 2D color $d=7$, and $\mathrm{KL}\le 0.8$~bit for BB18.

\Needspace{12\baselineskip}
\section{Empirical Exponential Decay of Excess Loss and Data Collapse}\label{sec:exp-collapse}

\begin{figure}[!htbp]
\centering
\includegraphics[width=0.62\textwidth]{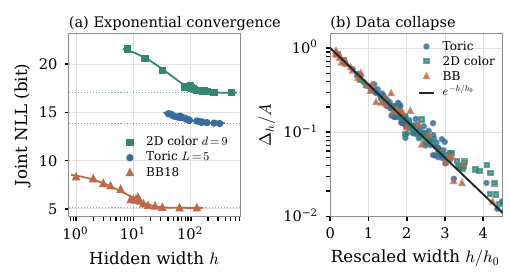}
\caption{Empirical exponential convergence of excess joint NLL and data collapse at $p=0.05$ after 25,000 steps. (a) Joint NLL versus hidden width $h$ for representative 2D color ($d=9$), toric ($L=5$), and BB18 instances; solid curves and dotted lines show exponential fits $L_{\rm plat}+Ae^{-h/h_0}$ and their fitted plateaus $L_{\rm plat}$. (b) Rescaled excess NLL $\Delta_h/A$ versus $h/h_0$ across all 16 toric, 2D color, and BB instances ($\Delta_h>0.025$ bits), compared with $e^{-h/h_0}$ (solid line).}
\label{fig:s-loss-collapse}
\end{figure}

Across 16 measured code instances at fixed bit-flip probability $p=0.05$ and 25,000 steps---syndrome-first BB ($N=18,36,54,60$), 2D color ($d=5,7,9,11$), and toric ($L=3,\ldots,10$)---the joint negative log-likelihood $\mathrm{NLL}(h)$ and excess log-loss $\Delta_h$ of Eq.~\eqref{eq:s-deltah} are well described as functions of hidden width $h$ by an empirical exponential law before a finite-width plateau:
\begin{equation}
 \mathrm{NLL}(h)\approx L_{\rm plat}+Ae^{-h/h_0},\qquad \Delta_h\approx Ae^{-h/h_0},
 \label{eq:s-exp-law}
\end{equation}
where $L_{\rm plat}$ denotes the large-width plateau under the 25,000-step budget, and $A$ and $h_0$ denote the fitted amplitude and characteristic width in this section. Figure~\ref{fig:s-loss-collapse}(a) shows representative fits for 2D color ($d=9$), toric ($L=5$), and BB18, and Fig.~\ref{fig:s-loss-collapse}(b) shows that rescaling $(h/h_0,\Delta_h/A)$ collapses all 16 decay curves onto the universal curve $e^{-h/h_0}$.

Across the 16 instances, the fitted parameters exhibit consistent empirical trends: the prefactors satisfy $A\lesssim\Delta_0$, where $\Delta_0=\sum_{t=1}^T\HH(s_t)-L_{\rm plat}$ is the zero-memory total-correlation baseline (since a memoryless model achieves at best the independent-marginal cross entropy $\sum_{t=1}^T\HH(s_t)$), and the characteristic width $h_0$ grows approximately linearly with $C_g^{\max}$ (defined in Sec.~\ref{sec:decode-benchmarks}\,A) within each code family. Inverting Eq.~\eqref{eq:s-exp-law} at a loss tolerance $\tau$ gives
\begin{equation}
 h_\tau = h_0(\ln A-\ln\tau),
 \label{eq:s-htau}
\end{equation}
which varies only logarithmically with $\tau$ and hits $h=1$ when $A\lesssim\tau$. Thus, changing the operational loss tolerance $\tau$ shifts the extracted widths logarithmically without altering the linear geometric and noise scaling trends reported in Figs.~3 and~4 of the main text.

\Needspace{12\baselineskip}
\section{Sequence Representations and Depolarizing Decoding Benchmarks}\label{sec:decode-benchmarks}

\Needspace{7\baselineskip}
\subsection{Sequence maximum and sequence representations (Fig.~5)}
For any complete token ordering $\mathbf s=(s_1,\ldots,s_T)$ of length $T$, let $C_g(t)$ denote the crossing count for the cut $A_t=(s_1,\ldots,s_t)$ and $B_t=(s_{t+1},\ldots,s_T)$ after token $t$, and define the sequence maximum
\begin{equation}
 C_g^{\max}=\max_{1\le t<T}C_g(t).
 \label{eq:s-cgmax}
\end{equation}
Figure~3 of the main text uses $C_g$ at a fixed geometric syndrome cut, which captures the same leading scaling as $C_g^{\max}$ under spatially local orderings. When comparing distinct token orderings and logical representatives on the same code, however, the bottleneck cut can shift across the sequence, so $C_g^{\max}$ is evaluated over all cuts.

On the periodic $L\times L$ toric code with $N=2L^2$ physical qubits, the torus edge-isoperimetric lower bound enforces $C_g^{\max}\ge 2L+2=\Omega(L)$ for any ordering. Both the spatially local original two-strip raster scan, which gives $C_g^{\max}=5L+O(1)$, and the optimized syndrome-first ordering, which satisfies $C_g^{\max}\le 3L$, therefore maintain area-law scaling $C_g^{\max}=\Theta(L)$. By contrast, a pessimized representation constructed via a checkerboard bipartition of $Z$ plaquettes or complementary stabilizer-equivalent logical representatives covering all $2L^2$ edges reaches volume-law scaling $C_g^{\max}=2L^2=\Theta(L^2)$.

All three triangular 2D color-code sequences compared in Fig.~5 of the main text place the logical label after the syndrome bits. Relative to the original ordering, the optimized representation modifies both the syndrome permutation and the stabilizer-equivalent logical representative to reduce cross-cut fault sharing across the sequence. By contrast, the pessimized construction appends an all-site, stabilizer-equivalent logical representative at the end of the sequence so that the final cut attains the physical-qubit upper bound $C_g^{\max}=N=(3d^2+1)/4$. In Fig.~5(a), passing widths are evaluated against the $0.8$-bit $\mathrm{KL}$ tolerance within 25,000 steps; in Fig.~5(b), all three models at $d=7$ and $h=16$ are trained under identical bit-flip noise ($p=0.05$) for 25,000 steps and evaluated on the same 65,536 error patterns.

\Needspace{7\baselineskip}
\subsection{Depolarizing-noise decoding benchmark settings (Table~I)}
In Table~I of the main text, each physical qubit undergoes $I$, $X$, $Y$, or $Z$ with probability $1-p$, $p/3$, $p/3$, or $p/3$ at $p=0.075$ under perfect syndrome measurements. The single-layer GRU processes the two-sector joint sequence $(\gamma,\beta)$ with $\gamma=(\gamma_X,\gamma_Z)$ and $\beta=(\beta_X,\beta_Z)$ containing independent syndrome checks and logical bits from both sectors, pretrained on $\mathcal L_{\rm joint}=-\mathbb E_P[\log_2 q_\theta(\gamma,\beta)]$ and fine-tuned with logical-conditional weighting $\mathcal L_\beta=-\mathbb E_P[\log_2 q_\theta(\beta\mid\gamma)]$ (batch size $16{,}384$). Given an observed syndrome $\gamma$, decoding outputs $\widehat\beta=\arg\max_\beta q_\theta(\beta\mid\gamma)$, and a block succeeds when every logical bit in both sectors is correct.

For 2D color $d=3,5$ and BB18, decoding success is evaluated exactly over the full syndrome distribution; for all other instances, the RNN and baseline decoders are scored on the same sampled physical errors ($200{,}000$ samples per toric or 2D color instance and $100{,}000$ per BB instance). The toric baseline uses correlated minimum-weight perfect matching in \texttt{PyMatching} 2.4.0 with correlations enabled in graph construction and decoding. For 2D color and BB codes, the baseline applies parallel normalized min-sum belief propagation independently in each sector (scaling factor $0.625$, at most $30$ iterations, marginal error probability $2p/3$) followed by combination-sweep OSD in \texttt{ldpc} 2.4.1 with order $\min(10,N-\operatorname{rank}H)$ for an $N$-column parity-check matrix $H$. Every baseline correction is verified to reproduce the full input syndrome and scored under the same joint-block logical success criterion as the RNN.